\documentclass[journal]{IEEEtran}
\usepackage[T1]{fontenc}
\usepackage{amsmath,amssymb}
\usepackage{newtxtext,newtxmath}
\usepackage{graphicx,booktabs,array,tabularx,xcolor}
\usepackage{cite}
\usepackage{algorithm,algpseudocode}
\usepackage[hidelinks]{hyperref}
\hypersetup{pdftitle={Power System Education in the AI Era: An Interactive and Personalized Learning Platform},
 pdfauthor={Buxin She},pdfsubject={Power engineering education}}
\newcommand{\pu}{\ensuremath{\mathrm{p.u.}}}
\newcommand{\jj}{\mathrm{j}}
\algrenewcommand\algorithmicrequire{\textbf{Input:}}
\newcolumntype{L}{>{\raggedright\arraybackslash}X}

\begin{document}
\title{Power System Education in the AI Era:\\ An Interactive and Personalized Learning Platform}
\author{Buxin~She,~\IEEEmembership{Member,~IEEE}}
\markboth{}{}
\maketitle

\begin{abstract}
Artificial intelligence (AI) is changing how power system engineering is taught and learned.
Beyond reading static textbooks and slides, students can now absorb a concept by interacting with it and receive help as soon as a question arises.
This paper presents an interactive and personalized learning platform that supports this way of learning.
Each lecture leads through four stages: concept, experiment, Python, and practice.
Students learn a concept, verify it in interactive visualizations that respond instantly, edit the same model in Python, and solve exercises with immediate feedback.
The online platform runs in the web browser through JavaScript and WebAssembly.
An AI tutor embedded in the platform gives personal guidance at every stage.
It is a large language model (LLM)-based agent that retrieves course materials and uses layered memory to personalize its answers.
The platform has been deployed in a power system course at Kansas State University.
Case studies from transformers to power flow illustrate how experiments and AI tutoring work together.
Finally, we discuss how instructors can define learning goals, guide students, and assess understanding in the AI era, and how this approach can transfer to other courses.
\end{abstract}

\section{Introduction}
\IEEEPARstart{P}{ower} system education has evolved with the tools available for teaching.
Slides joined the blackboard, and analysis software let students study networks too large to solve by hand~\cite{matpower}.
With artificial intelligence (AI), especially large language models (LLMs), students can now ask a general chatbot and receive an answer at once.
However, the answers of these LLM assistants are not organized around a course with specific learning goals.
The design of an AI tool affects how much students learn.
In a field experiment at a high school, practice with a standard chat interface lowered later exam scores by 17\%, while a tutor that gave hints instead of answers caused almost no loss~\cite{bastani}.
These observations point to a trend toward learning tools built around a course, from interactive simulations to AI tutors.

Interactive tools build on a long tradition of learning by doing in power engineering.
For example, synthetic grids and simulators connect operating actions to power system responses~\cite{birchfield, realtime}.
Some other projects let students design a droop controller~\cite{peng} and examine state estimation residuals~\cite{estimate}.
A web-based digital twin also serves training and education~\cite{lei}.
Recent browser tools remove the installation step for power flow studies~\cite{talkington} and lecture simulations~\cite{dao}.
These tools make learning interactive, but most offer little personal guidance when a student has a question.

AI tutors have entered engineering courses more recently.
Some retrieve lecture materials before they respond~\cite{rag,aitutor}, while others such as AITEE read a circuit diagram and simulate the circuit to support their numerical answers~\cite{aitee}.
Similar ideas have reached power engineering, where AI can inspect the study on the screen~\cite{talkington} and explain results as students change parameters~\cite{dynamics}.
Other work teaches AI methods themselves through executable notebooks~\cite{yin}.
With tools and memory, LLM agents can take AI tutors further~\cite{react, coala, memgpt}.

These studies raise a broader question about what power system education should offer in the AI era.
Explanations are now available at any time, but understanding still depends on a student's own effort.
A course should therefore let students explore a system and think about its results.
We see three directions for development.
First, interactive models and AI tutoring can work together in every lecture, so that the tutor responds to the result a student has just obtained.
Second, a tutor with memory can relate a new question to an earlier difficulty, while the student controls what is remembered.
Third, simulation modules verified in advance can provide results without relying on real-time AI.
This limits the effect of AI hallucinations, which students may not notice~\cite{varsity}.

Following these directions, this paper develops an interactive and personalized learning platform for ECE 685, Power System Design, at Kansas State University~\cite{course}. Each lecture joins an interactive lesson with an AI tutor that gives guidance throughout. A student can ask about the voltage on the screen and then check the explanation with the same model. The lessons are public, and the tutor is available with an invitation code. The platform can serve as a template for power system courses, and the approach can transfer to other courses that build on mathematics, physics, and simulation. The main contributions are as follows.
\begin{enumerate}
\item We propose a teaching system for power engineering courses in the AI era.
It keeps the class and course loops of a conventional course and adds a study loop, in which each student works with the platform before and after class.
\item We develop an online interactive platform for power system education.
Every lecture has four stages, including concept, experiment, Python, and practice.
Interactive visualizations can respond to every change of input, and Python runs in the browser through WebAssembly, so students can start directly without any installation or setup.
\item We develop a personalized AI tutor that supports all four stages.
It is an LLM agent that draws on course materials and the student's learning activity.
Layered memory lets it tailor its answers to each student, who keeps control of the learning record.
\end{enumerate}

The rest of this paper is organized as follows. Section~\ref{sec:rethinking} discusses power system education in the AI era and the proposed teaching system.
Section~\ref{sec:platform} presents the interactive learning platform, and Section~\ref{sec:tutor} presents the AI tutor.
Section~\ref{sec:cases} showcases the deployed platform with three case studies.
Section~\ref{sec:recommendations} discusses teaching and learning in the AI era and the transfer to other courses, and Section~\ref{sec:conclusion} concludes the paper.

\section{Rethinking Power System Education in the AI Era}
\label{sec:rethinking}

This section discusses how power system education is changing and proposes a teaching system in response.

\subsection{Changes and Requirements}
\label{sec:changes}

When information is available almost anywhere, a course has to offer more than content.
Students need a setting in which they can interact with a system and see how it responds.
They also need AI support that fits what they are working on and what they find difficult.

\subsubsection{From One-Way Delivery to Interaction}
Textbooks and slides can only send information in one direction.
Simulation software gives students some feedback, but usually after they have mastered the underlying concepts.
Its built-in messages report routine errors and offer little insight into the physics behind them.
We therefore suggest web pages that support interaction during the learning itself.
Beyond the slides, such a page can include practice exercises and live questions and answers with AI tutors.
More importantly, it should contain embedded interactive modules, in which a student can drag a slider to change a parameter and see the result at once.

Interaction here means that a student gives an input in real time and receives immediate feedback.
In a conventional course, this exchange takes place with the instructor.
A web page can offer the same exchange at any time.
It visualizes the result and explains why an answer is right or wrong.
Such two-way exchange can be more effective than one-way delivery, as studies of active learning in science and engineering suggest~\cite{freeman}.

\subsubsection{From General Answers to Personalized Support}
AI can explain a topic to each student at any time, which one instructor cannot do for a whole class.
This matters because students in the same class have different backgrounds and are rarely at the same stage.
One student may still confuse line and phase voltages, while another asks why a converged power flow has the wrong bus type.
Even the same question can need different answers, depending on what the student has just tried and what has caused difficulty before.
LLM-based AI agents now make such support possible across a whole course, because they can understand open questions and keep a memory of each student's work.
Knowing where a student stands, a personal tutor can help the student connect a result to the physical laws behind it.

\subsection{A Teaching System with Three Loops}
\label{sec:loops}

\begin{figure}[t]
\centering\makebox[\linewidth]{\includegraphics{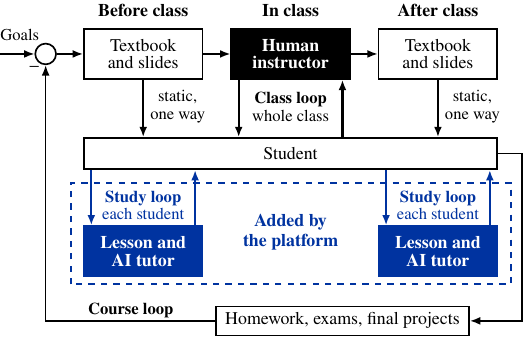}}
\caption{Proposed teaching system with three feedback loops.}
\label{fig:loops}
\end{figure}

The teaching system in Fig.~\ref{fig:loops} brings interaction and personalized support into a conventional course.
It builds on the analogy between teaching and feedback control, which has been used to revise courses from exam results~\cite{stocco}.
The learning goals serve as the reference input of this system, and the instructor defines them.
A conventional course already has two feedback loops, because the instructor responds to students in class and adjusts the course after grading their work.
Outside class, however, the textbook and slides work in one direction, and a misunderstanding may remain until an office hour.
The platform adds a study loop to fill this gap, and the three loops then have different tasks.
\begin{itemize}
\item \emph{Study loop}: Before and after class, each student works with the lesson and the AI tutor at an individual pace. The preview prepares questions for class, and the review applies the key ideas and looks for mistakes.
\item \emph{Class loop}: The instructor guides students through the main ideas and leads discussions among them.
\item \emph{Course loop}: Homework, exams, and final projects show the instructor what students have learned across lectures. The instructor then finishes the evaluation and adjusts the plan.
\end{itemize}

The human instructor and the AI tutor have complementary duties.
The instructor defines the learning goals, guides the class, and assesses the result, while the tutor gives each student individual support.
The tutor can help when the instructor is not present, and it works from the course materials that the instructor has chosen.
The next two sections present the interactive learning platform that supports the study loop, together with its embedded AI tutor based on an LLM agent.
Section~\ref{sec:recommendations} then returns to the role of the instructor.

\section{Interactive Learning Platform}
\label{sec:platform}

This section presents the design and implementation of the interactive learning platform, which turns each lecture into a web-based lesson where students act on a physical model and see the result at once.

\subsection{Lesson Design}
\label{sec:lesson}

\begin{figure*}[t]
\centering
\makebox[\linewidth]{\includegraphics{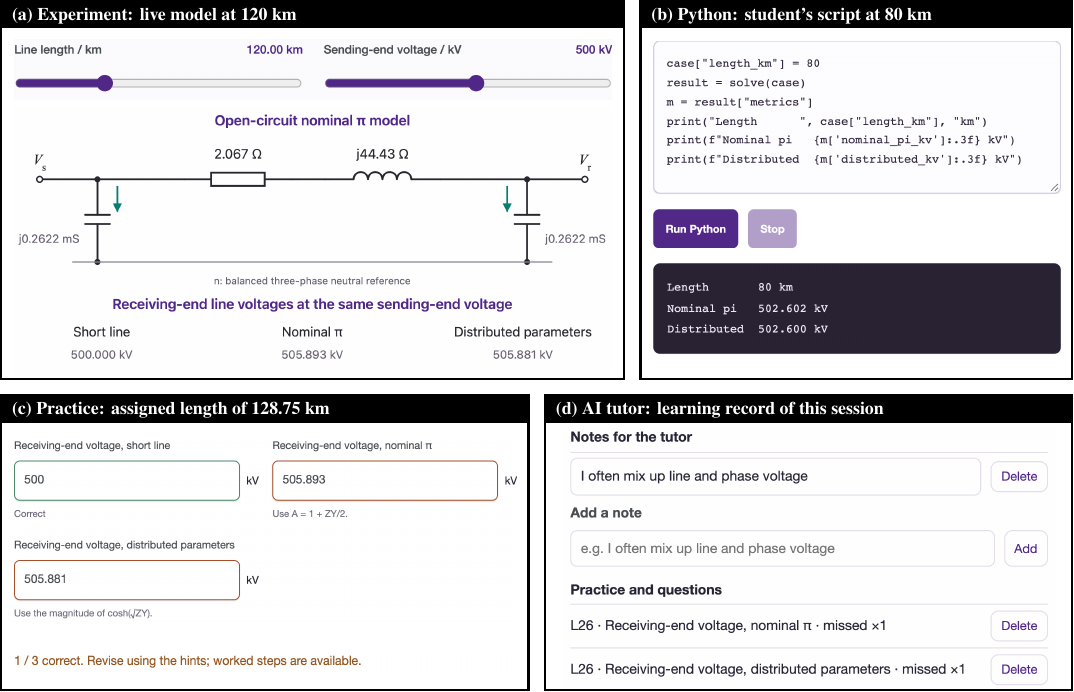}}
\caption{One study session on an open-circuit 500-kV line. (a)~Experiment. (b)~Python. (c)~Practice. (d)~Learning record for the AI tutor.}
\label{fig:interface}
\end{figure*}

A lesson leads the student through four stages on one web page.
All of them share the same topic and the corresponding power system model.
Fig.~\ref{fig:interface} shows the last three stages for an open-circuit 500-kV line.
\begin{itemize}
\item \emph{Concept}: The student reads the lecture slides and the key equations, which are shown together with a diagram of the physical model.
A worked example then substitutes a set of data into the equations step by step.
\item \emph{Experiment}: The same model and data become an interactive visualization, called the live model below.
When the student changes an input, such as the line length, the circuit and the plots change at once.
\item \emph{Python}: The same model is available as an editable program, in which the student can sweep a parameter or change an equation in the solver.
\item \emph{Practice}: An exercise asks for numerical answers and a conceptual judgment.
\end{itemize}

The first two stages suit the preview before class, and the last two suit the review after class.
The student sees the same phenomenon in equations, plots, and code, which can support learning when each form helps to interpret the others~\cite{deft}.
During the learning process, the student can ask the AI tutor about any stage, and the tutor can refer to the current model and the student's learning record.
The AI tutor design is presented in Section~\ref{sec:tutor}.

\subsection{Web Implementation}
\label{sec:web}

\begin{figure*}[t]
\centering
\makebox[\linewidth]{\includegraphics{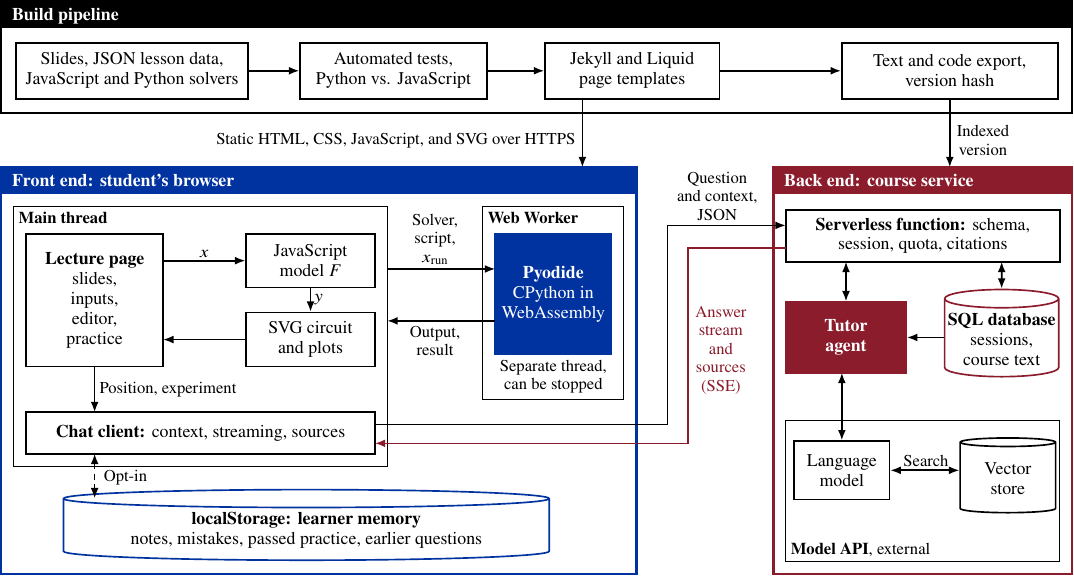}}
\caption{Architecture of the learning platform with its front end, back end, and build pipeline.}
\label{fig:architecture}
\end{figure*}

As Fig.~\ref{fig:architecture} shows, the platform consists of a front end in the student's browser, a back end that runs the AI tutor, and a build pipeline that supplies both with the same course content.
The main design decision is to run every circuit calculation in the front end.
Here each lesson is a set of static files, so it still works when the back end is unavailable.

\subsubsection{Front End}
Each lecture is an HTML page whose components are written in plain JavaScript without an application framework.
The KaTeX library typesets the equations, and the circuits and plots are drawn as scalable vector graphics (SVG), which the page generates again after every change of input.
The components communicate through browser events.
The slide reader announces each page change, and the practice form announces each submission with the item and the decision.
Moreover, the chat client listens to these events and reads the current inputs and results from the live model, so it knows what the student is working on.

\subsubsection{Back End}
The back end is a serverless function on Cloudflare Pages, which runs at the network edge and keeps no state between requests.
It stores sessions and course records in a cloud SQL database (Cloudflare D1) and calls an external interface for the language model and the vector store.
The front end sends two types of requests in JSON format.
The first exchanges an invitation code for a session, and the second carries a question with its context.
The answer returns as server-sent events (SSE), so the student can read it while it is being written.

\subsubsection{Build Pipeline}
All course content is kept as source files under version control.
A JSON file defines each model, from the inputs with their ranges and units to the practice items with their tolerances and hints.
The site generator Jekyll combines these definitions with the slides and derivations through templates in the Liquid language.
The text of the same pages and the Python solvers are then exported as records for the AI tutor, so the tutor and the student work from the same material.

Automated tests run before each release.
Because each model is written in both JavaScript and Python, the tests can compare the two versions, and they also check physical balances and page links.

\subsection{Computation in the Browser}
\label{sec:compute}

\begin{figure}[t]
\centering
\makebox[\linewidth]{\includegraphics{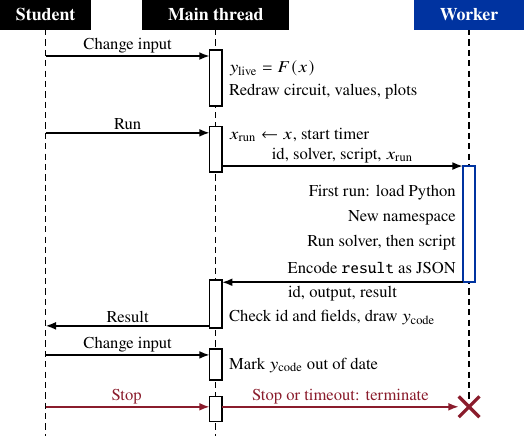}}
\caption{Message sequence between the page and the Python worker.}
\label{fig:runtime}
\end{figure}

The browser runs each power system model in JavaScript for the live display and in Python for the student's program.

\subsubsection{Live Power System Model}
Each model is a JavaScript function $y=F(x)$.
The input vector $x$ holds the values that the student sets on the page.
The output $y$ holds the electrical results and the data for the curves, together with numerical checks such as a power balance.
When an input changes, the page evaluates $F$ for the new $x$ and redraws the whole display from the same $y$, so the circuit and the plots always show the same case.

\subsubsection{Python Program}
The student's program runs through Pyodide~\cite{pyodide}, which is the standard CPython interpreter compiled to WebAssembly, a binary format that browsers execute in an isolated environment~\cite{wasm}.
Similar environments have removed installation barriers in programming courses~\cite{pyodideu}.
The interpreter lives in a Web Worker, a thread separate from the page, so a long calculation will not freeze the lesson.

Fig.~\ref{fig:runtime} shows one run.
When the student presses Run, the page copies the current inputs to $x_{\rm run}$ and sends them to the worker with a run number, the solver source, and the student's script.
The first run downloads the interpreter, and later runs reuse it without further packages because the solvers use only the Python standard library.
Every run starts in a new namespace, so a variable left over from an earlier run cannot hide an error.
The worker returns the printed output and the variable \texttt{result}, encoded as JSON with finite numbers only.

\subsubsection{Separate Results}
The live display, the program, and the exercise evaluate one model separately as
\begin{equation}
 y_{\rm live}=F(x),\quad y_{\rm code}=\widetilde F\bigl(g(x_{\rm run})\bigr),\quad
 y_{\rm practice}=F(x_0).
 \label{eq:points}
\end{equation}
Here $x_0$ denotes the assigned inputs, and $g$ represents changes that the script makes to the inputs.
In Fig.~\ref{fig:interface}, for example, the line is 120~km long in the experiment, 80~km in Python, and 128.75~km in the practice.
The student can also edit the Python solver $\widetilde F$.
Three rules keep the results apart.
\begin{itemize}
\item Changing an input on the page marks the last Python result as out of date.
\item Editing the program never changes the inputs on the page.
\item The exercise always uses $x_0$, and an entry $a$ is accepted when $|a-y_{\rm practice}|$ is within the tolerance displayed beside the field.
\end{itemize}
This separation also helps the tutor, which can tell from the attached results which case a question concerns.

\section{Personalized AI Tutor}
\label{sec:tutor}

This section presents the design and implementation of the AI tutor, which helps students understand the results they see in a lesson and adapts its answers to their own work.

\subsection{Tutor Design}
\label{sec:tutordesign}

After the session in Fig.~\ref{fig:interface}, a student might ask \emph{Why is my voltage lower?}
A teaching assistant beside the student would look at the screen and recall what the student found difficult last week.
The tutor is designed to do the same, and its design has three parts.
\begin{itemize}
\item \emph{Context}: The tutor sees what the student is working on.
The open slide and the latest results are sent together with the question.
\item \emph{Memory}: The tutor remembers the student's earlier work.
A learning record keeps notes, missed practice, and earlier questions from one session to the next.
The student decides whether to turn it on.
Following research on open learner models~\cite{bull}, the student can also view the record and delete any entry, as in Fig.~\ref{fig:interface}(d).
\item \emph{Guidance}: The tutor leads the student back to the lesson.
It links to the course pages that support its answer and can suggest a calculation for the student to run in Python.
\end{itemize}

For the question above, the tutor could explain that the Python run uses a shorter line, which has a smaller voltage rise.
It could then suggest that the student compare the two lengths in the live power system model.

\subsection{Agent Implementation}
\label{sec:agent}

\begin{figure*}[t]
\centering
\makebox[\linewidth]{\includegraphics{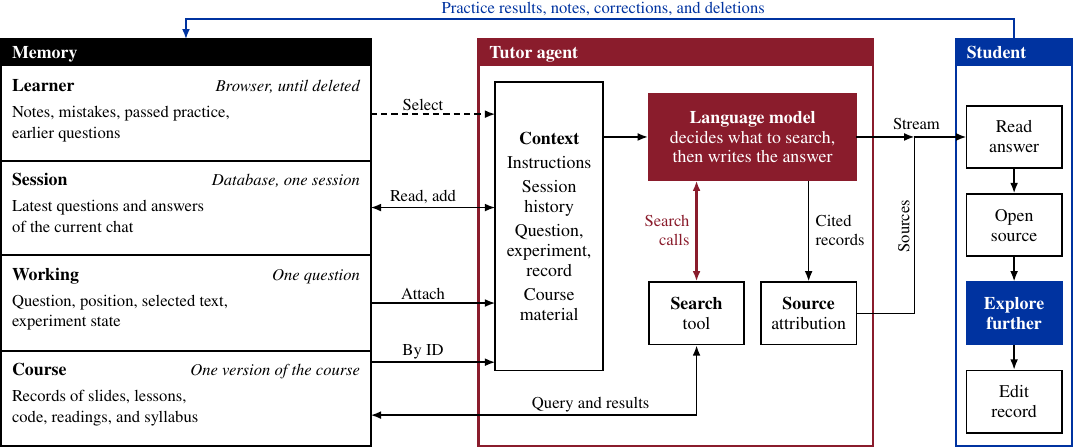}}
\caption{Tutor agent and its four memory layers.}
\label{fig:agent}
\end{figure*}

The tutor is an LLM agent, which combines an LLM with tools and memory and lets the model decide its next step from what it has observed~\cite{react,coala}.
Fig.~\ref{fig:agent} shows its parts, with a dashed arrow for the optional learning record.
Algorithm~\ref{alg:agent} lists one turn, which runs in the back end of the platform.

\begin{figure}[t]
\centering
\makebox[\linewidth]{\includegraphics{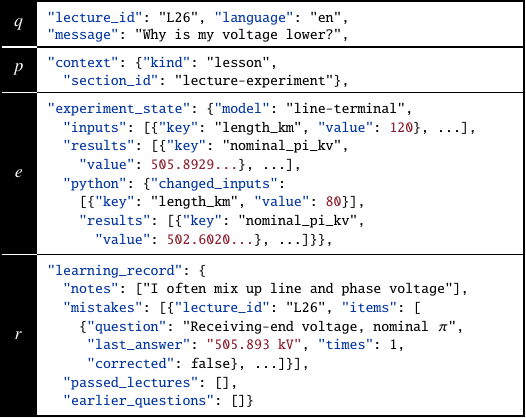}}
\caption{Message sent with one question.}
\label{fig:message}
\end{figure}

\begin{algorithm}[t]
\caption{One Turn of the Tutor Agent}
\label{alg:agent}
\footnotesize
\begin{algorithmic}[1]
\Require question $q$, position $p$, experiment $e$, record summary $r$
\State Check the fields, types, and lengths of $(q,p,e,r)$
\State Reserve one call within the usage limits
\State $v\gets$ active version of the course collection
\State $D_p\gets$ record at $p$ and verified notes for the lecture, from $v$
\State $H\gets$ last exchanges of this session, if they used $v$
\State $C\gets[\,I,\,H,\,(q,p,e,r),\,D_p\,]$
\Repeat
 \State The model writes a search query from $C$
 \State $C\gets C\,\cup$ search results from $v$
\Until{the model needs no further material or reaches the search limit}
\State Stream the answer $y$ to the browser
\State Look up each cited record in $v$ and add its link
\State Add $(q,p,y)$ to $H$, keep the latest exchanges, discard $e$ and $r$
\State \Return $y$ and links to its sources
\end{algorithmic}
\end{algorithm}

\subsubsection{Context Construction}
The context is the text that the LLM reads before it answers, and the platform builds it anew for each question.
Fig.~\ref{fig:message} shows the message that the browser sends after the session in Fig.~\ref{fig:interface}, shortened at the dots.
Besides the question $q$, it carries three items.
The position $p$ identifies the open slide and any text that the student has selected.
The experiment state $e$ contains the inputs and results of the live model and of the last Python run.
The summary $r$ comes from the learning record.

Each item resolves a different ambiguity.
In this example, $e$ shows that ``my voltage'' is probably the 80-km result of the script, and $r$ shows that the student entered 120-km results for a 128.75-km exercise.
The back end then combines the message with its own data into the context
\begin{equation}
 C=\bigl[\,I,\;H,\;(q,p,e,r),\;D_p\,\bigr],
 \label{eq:context}
\end{equation}
where $I$ denotes the fixed instructions, $H$ the recent exchanges of the chat, and $D_p$ the course material at the student's position.

\subsubsection{Retrieval-Augmented Generation}
Course material reaches the agent through retrieval-augmented generation~\cite{rag}, which here has two steps.
The back end first looks up $D_p$ by its identifier, so the page in front of the student is always included.
The agent then calls a search tool on the vector store, which indexes the whole collection.
It writes the query itself after reading the context, so a vague question can become a specific query about the open-circuit voltage of a nominal $\pi$ line.

\subsubsection{Source Attribution}
An LLM can make up a reference.
The agent therefore does not write links itself.
It only reports which course records it used, and the back end looks up each record and adds the link.
Every link thus leads to a real course page, which the student can open and compare with the answer.

\subsection{Memory Management}
\label{sec:memory}

The context of an LLM is limited, and unrelated history adds cost and delay.
The platform therefore separates memory into four layers, following the distinction between working and long-term memory in agent design~\cite{coala}.
As the left part of Fig.~\ref{fig:agent} shows, the layers differ in what they hold and how long they last.
The working layer is the message in Fig.~\ref{fig:message}, and the other three persist longer.

\subsubsection{Learner Layer}
The learning record is kept in the browser's local storage, and every entry can be traced to something the student did.
For each practice item $m$, the record keeps the lecture $\ell_m$, the last wrong answer, the number of wrong attempts $n_m$, and a flag $f_m$.
A wrong answer increases $n_m$ by one and sets \mbox{$f_m=0$}, and a later correct answer sets \mbox{$f_m=1$}.
The record also keeps recent questions and the notes that the student writes about difficulties.

Only a summary is sent, because the whole record would reveal more than necessary.
For a question in lecture $\ell$, the browser considers the set
\begin{equation}
 \mathcal M(\ell)=\{\,m:\ \ell_m=\ell\ \text{ or }\ f_m=0\,\},
 \label{eq:select}
\end{equation}
which leaves out corrected mistakes from other lectures.
From this set, it keeps a limited number of items.
Priority goes to the current lecture and, within each lecture, to unresolved items and then to those with a larger $n_m$.
The summary also contains the student's notes, the lectures passed, and earlier questions.

\subsubsection{Session Layer}
The back end keeps the latest exchanges of a session so that the student can ask a follow-up question.
The experiment state and learning record are sent again with each question and are never stored with the session.

\subsubsection{Course Layer}
General knowledge alone is insufficient for a course, because textbooks differ in transformer sign conventions and iteration rules.
The platform therefore keeps a collection of records from the course itself.
The records cover the slides, lessons, and Python solvers, together with the readings and the syllabus.
Verified notes prepared by the instructor are also included, so the tutor can give a reference even if the student has not opened the slide.

\subsubsection{Privacy}
The learning record stays in the student's browser.
The instructor cannot see it, and the back end does not write the summary to its logs.
The LLM provider processes the summary with the question, as the interface states.

\section{Case Studies on the Deployed Platform}
\label{sec:cases}

The platform has been deployed in ECE 685, Power System Design, at Kansas State University~\cite{course}.
This section introduces the deployed platform and then walks through three representative modules.

\subsection{Deployed Platform}
\label{sec:deployed}

\begin{figure*}[t]
\centering\makebox[\linewidth]{\includegraphics{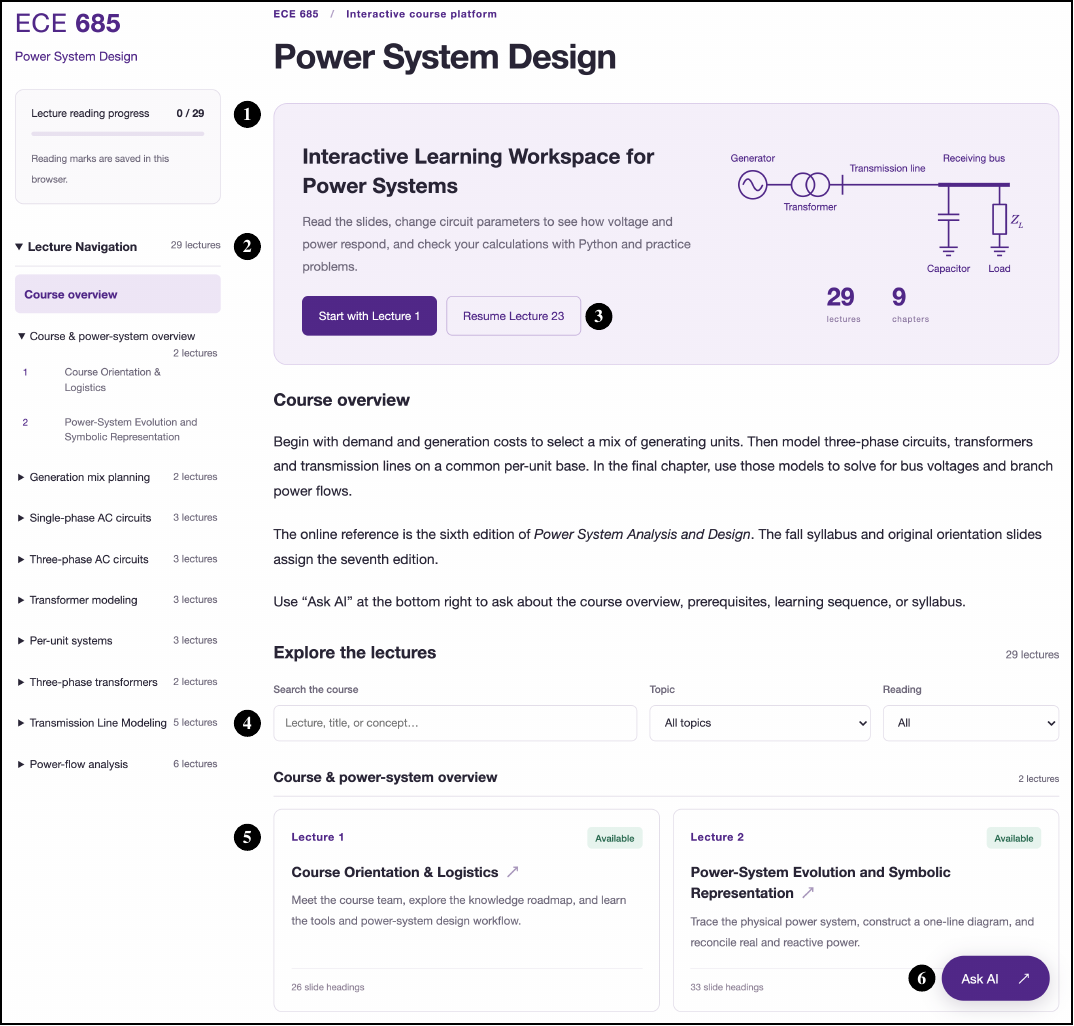}}
\caption{Home page of the deployed platform.}
\label{fig:home}
\end{figure*}

The course has 29 lectures in nine chapters, which lead from generation planning through three-phase circuits, transformers, and transmission lines to power flow.
Every lecture follows the four stages in Section~\ref{sec:lesson}.
The AI tutor draws on 1,777 records of the course.
For confidentiality, the materials for homework, exams, and final projects are not posted on the public platform.

Fig.~\ref{fig:home} shows the home page, which begins with a short overview of the course.
Its main elements are numbered in the figure.
\begin{enumerate}
\item \emph{Reading progress}: A progress bar counts the lectures that the student has marked as reviewed.
\item \emph{Lecture navigation}: The menu lists all nine chapters and stays beside the content on every lecture page.
\item \emph{Start and resume}: Two buttons open the first lecture or return to the last one visited.
\item \emph{Search and filters}: Students can find a lecture by a concept, and filter the list by topic and reading status.
\item \emph{Lecture cards}: Each card summarizes one lecture and opens its page with the four stages.
\item \emph{Ask AI}: This button opens the tutor, which answers questions about the opened lectures.
\end{enumerate}
The lessons are open to the public, while the tutor requires an invitation code from the instructor.

The following subsections showcase these features with three representative modules from transformers to power flow.
In each module, a student can run an experiment, ask the tutor a question about it, and return to the model to explore further.

\subsection{Transformer: Does the Choice of Base Matter?}

Lecture 18 studies a 60-MVA, 138/13.8-kV wye--delta transformer with a series impedance of $z_{\rm N}=0.006+\jj0.09$~\pu{} on its own base.

\subsubsection{Experiment}
The student compares a three-phase base power $S$ of 60~MVA with one of 100~MVA.
The reactance rises from 0.09 to 0.15~\pu, while the equivalent resistance in each phase of the delta stays at $0.0571~\Omega$.
The voltage ratio has disappeared from the circuit, but the voltage on the low-voltage side still lags by $30^\circ$ at no load.

\subsubsection{Question}
The student opens the slide and asks why the ratio disappears while the angle remains.
The tutor explains that the base voltages are positive real numbers, so dividing by them removes a ratio of magnitudes and cannot rotate a phasor.

\subsubsection{Exploration}
\begin{figure}[t]
\centering\makebox[\linewidth]{\includegraphics{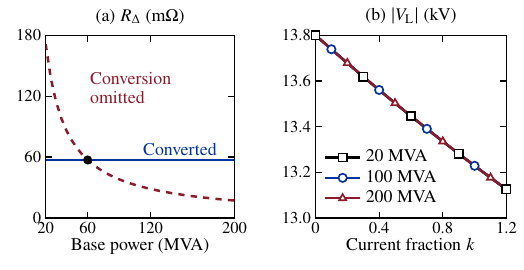}}
\caption{Transformer case. (a)~Equivalent delta resistance with and without base conversion. (b)~Voltage on the low-voltage side for three base powers.}
\label{fig:bank}
\end{figure}

The student then checks whether the base power $S$ changes the actual voltage.
For a current equal to a fraction $k$ of its rated value, at 0.9 power factor lagging and with $1\angle0^\circ$~\pu{} on the high-voltage side, the model gives
\begin{equation}
 v_{\rm L}=(1-z\,i_{\rm H})e^{-\jj\pi/6},\quad z=\frac{S}{60}z_{\rm N},\quad |i_{\rm H}|=\frac{60}{S}k.
 \label{eq:bank}
\end{equation}
A larger $S$ raises the per-unit impedance $z$ and lowers the per-unit current $i_{\rm H}$ by the same factor, so the voltage in kilovolts stays the same, as the overlapping curves in Fig.~\ref{fig:bank}(b) show.
If the student forgets to convert the impedance, the resistance in ohms wrongly changes with $S$, as shown in Fig.~\ref{fig:bank}(a).

\subsection{Transmission Line: Why Does the Receiving-End Voltage Rise?}

Lecture 23 compares three models of an open-circuit 500-kV line.
For length $\ell$ in kilometers, series impedance $z'=0.01722+\jj0.3703~\Omega/{\rm km}$, and shunt admittance $y'=\jj4.370~\mu{\rm S}/{\rm km}$, the receiving-end voltage is $500/|A|$ in kilovolts, where
\begin{equation}
 A_{\rm short}=1,\quad A_{\pi}=1+\frac{z'y'\ell^2}{2},\quad
 A_{\rm dist}=\cosh\bigl(\sqrt{z'y'}\,\ell\bigr).
 \label{eq:line}
\end{equation}

\subsubsection{Experiment}
The student lengthens the line and sees the receiving-end voltage rise above 500~kV in the nominal $\pi$ and distributed-parameter models, which is known as the Ferranti effect.
The short-line model shows no rise because it has no shunt branch.

\subsubsection{Question}
The student asks the tutor to compare the three receiving-end voltages and explain the effect of line charging.
The answer, shown in part in Fig.~\ref{fig:check}(a), explains that a line can carry charging current even when the load current is zero.
Its three voltages are correct to two decimal places, and its sources point to the right lecture.

\subsubsection{Exploration}
\begin{figure}[t]
\centering\makebox[\linewidth]{\includegraphics{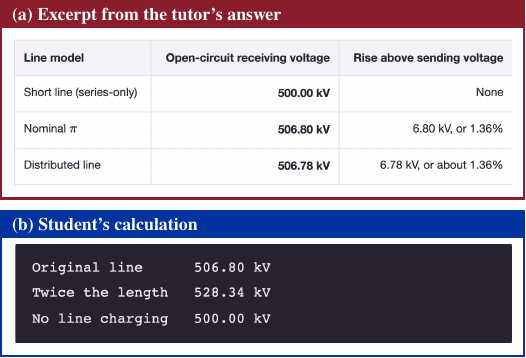}}
\caption{Receiving-end voltages of the open-circuit line. (a)~Excerpt from the tutor's answer. (b)~Student's calculation.}
\label{fig:check}
\end{figure}

The student then tests this explanation in Python with the nominal $\pi$ model, as shown in Fig.~\ref{fig:check}(b).
Without the shunt admittance, the receiving-end voltage stays at 500~kV, so line charging is indeed the cause of the rise.
When the line is twice as long, the rise grows from 6.8 to 28.3~kV, or about four times, as the term $\ell^2$ in (\ref{eq:line}) suggests.

\subsection{Power Flow: Does the Order of the Buses Matter?}

\begin{figure}[t]
\centering\makebox[\linewidth]{\includegraphics{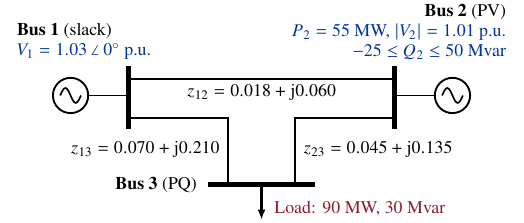}}
\caption{Three-bus system with branch impedances in per unit on a 100-MVA base.}
\label{fig:network}
\end{figure}

Lecture 27 applies the Gauss--Seidel method to the three-bus system in Fig.~\ref{fig:network}, where the generator at bus 2 regulates its voltage at 1.01~\pu{} within its reactive power limits.

\subsubsection{Experiment}
The live model updates bus 3 and then bus 2 in each iteration.
The student steps through the first iteration and sees the reactive power of the generator change from $-17.7$~Mvar just before bus 2 is updated to $-20.5$~Mvar when the iteration ends.

\subsubsection{Question}
The student asks why the two values differ.
The tutor explains that the first value is an intermediate estimate, calculated before the voltage at bus 2 is updated.

\subsubsection{Exploration}
\begin{figure}[t]
\centering\makebox[\linewidth]{\includegraphics{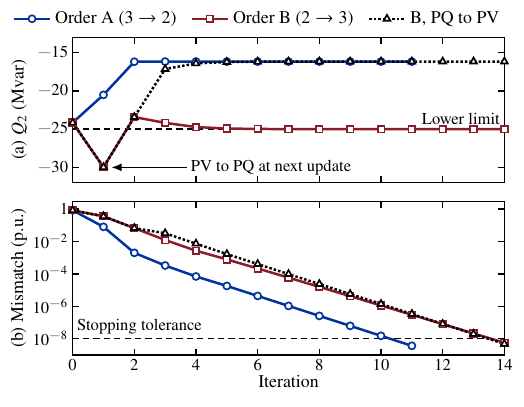}}
\caption{Gauss--Seidel iterations with two bus orders. (a)~Reactive power of the generator at bus~2. (b)~Power mismatch.}
\label{fig:trace}
\end{figure}

Since each update depends on the one before, the student then reverses the order of the two buses in Python.
Both runs in Fig.~\ref{fig:trace} converge, yet they end at different solutions.
Order A holds the voltage at 1.01~\pu{} with $-16.2$~Mvar, while order B ends at 1.005~\pu{} with the generator at its lower limit of $-25$~Mvar.
The reason is that the estimate in order B falls below the limit early in the run, and the lecture's solver then keeps bus 2 as a PQ bus.
A generator that absorbs its maximum reactive power should have a voltage at or above its setpoint~\cite{zhao,molzahn}, so the solution of order B is not acceptable.
When the student lets bus 2 switch back to a PV bus, order B also reaches the solution of order A, as the dotted line in Fig.~\ref{fig:trace} shows.
The order of the buses can therefore matter, and convergence does not necessarily mean that a solution is right.

\section{Recommendations for Future Power System Education}
\label{sec:recommendations}

This section looks beyond the platform and discusses teaching and learning in the AI era and the transfer of this approach to other courses.

\subsection{Teaching and Learning in the AI Era}

Answers and explanations are now easy to obtain, but understanding still takes a student's own effort.
The instructor can decide where this effort should go and guide students through it.
Table~\ref{tab:goals} connects our suggestions on learning goals, class activities, and assessment.

\begin{table}[t]
\caption{Learning Goals, Class Activities, and Assessment in the AI Era}
\label{tab:goals}
\centering\footnotesize
\begin{tabularx}{\columnwidth}{@{}>{\raggedright\arraybackslash}p{.2\columnwidth}L>{\raggedright\arraybackslash}p{.36\columnwidth}@{}}
\toprule
Learning goal & Activity in class & Assessment\\
\midrule
Physical laws & Predict the response before an experiment. & Exam without AI on a new system.\\[3pt]
Modeling & Compare models and discuss their assumptions. & Project that justifies the choice of model.\\[3pt]
Use of AI & Complete a design with AI and verify the result. & Report on how AI was used and verified.\\[3pt]
Collaboration & Defend a design choice in a discussion. & Oral presentation with questions from classmates.\\
\bottomrule
\end{tabularx}
\end{table}

\subsubsection{Learning Goals}
The first task of the instructor is to define what students should understand and which ability shows this understanding.
In a power system course, the main goal is to internalize the physical laws, such as the balance of power and the relation between reactive power and voltage.
These laws stay the same when the software or the AI model changes.
A student who has internalized them can predict how a system will respond and can reject a result that is physically impossible.
With this foundation, students can learn to choose a suitable model, use AI critically, and work with others.

\subsubsection{Guidance in Class}
The instructor can also guide the process that leads to these goals.
Students who rely on AI for answers may skip the thinking that builds understanding~\cite{bastani}.
In class, the instructor can ask for a prediction first and show how an experienced engineer questions a result.
Asking a good question is also worth teaching, because the help from a tutor depends on what the student asks.
The study loop makes time for this guidance.
When students learn the basics with a tutor before class, class time can go to more advanced problems, as the authors of a controlled study on AI tutoring suggest~\cite{kestin}.

\subsubsection{Communication and Collaboration}
Students who learn with AI still need to learn with other people.
Power systems are planned and operated by teams, and accreditation criteria expect engineering graduates to communicate and work in a team~\cite{abet}.
An AI tutor answers one student at a time, while a discussion among classmates brings different views and asks each student to defend a position.

\subsubsection{Assessment}
Grading should show whether students have reached the learning goals, since a correct answer alone no longer does.
Homework can allow AI when it asks for reasons and checks, while exams without AI show what students have internalized.
The learning record could also help the instructor adjust the course.
It is now private to each student, but with their consent, an anonymous summary could show which topics need more class time.

\subsection{Transfer to Other Courses}

This approach can serve other courses that build on mathematics, physics, and simulation, such as circuits, control systems, and electromagnetics.
Their laboratories are often dry labs, in which the experiment is a calculation and can therefore run on a web page.
Courses with physical equipment can also use such web pages to prepare for the laboratory, where students still learn hands-on skills.
Three parts of this work can be transferred.
\begin{itemize}
\item \emph{Idea}: A course keeps its class and course loops and adds a study loop.
Students work with a model first, so their conversation with the tutor starts from their own results.
\item \emph{Format}: Each lesson follows one physical question through concept, experiment, Python, and practice.
A control course, for example, could ask why a higher gain can make a system unstable.
\item \emph{Technology}: The model and Python run in the browser, and the LLM agent builds its context from the experiment, the course materials, and the learning record.
\end{itemize}

\section{Conclusion}
\label{sec:conclusion}

This paper presents an interactive and personalized learning platform for power system education in the AI era.
The platform supports a study loop before and after class, while the instructor still leads in class and assesses the work.
Each lecture leads from concept to experiment, Python, and practice in the student's browser, and an AI tutor gives guidance based on the course materials and the student's own work.
The platform has been deployed in a complete course at Kansas State University.
Three case studies from transformers to power flow show this learning process in practice.

Although answers and explanations are now easy to obtain, understanding still depends on a student's own effort.
The role of the instructor is therefore to define the learning goals, guide students to internalize the physical laws, and encourage them to learn from one another.
Future work will explore this role further and put it into practice in class.
It will also extend the platform to power system dynamics and other courses, and study its use in power engineering subjects with hands-on experiments.

\section*{Acknowledgment}
The author thanks Prof. Anil Pahwa, who previously taught ECE~685 at Kansas State University, for providing the basic materials of this course.
The author also thanks J.~D. Glover, T.~J. Overbye, M.~S. Sarma, and A.~B. Birchfield, the authors of the textbook \emph{Power System Analysis and Design}, which was the main reference in preparing the course.

OpenAI Codex and Anthropic Claude assisted with the writing and with the development of the platform.
The author takes full responsibility for the content of this paper.

\bibliographystyle{IEEEtran}
\bibliography{references}
\end{document}